\documentclass[conference]{IEEEtran}
\IEEEoverridecommandlockouts
\usepackage{cite}
\usepackage{amsmath,amssymb,amsfonts}
\usepackage{algorithmic}
\usepackage{graphicx}
\usepackage{textcomp}
\usepackage{xcolor}
\usepackage{algorithm}
\usepackage{xurl}
\usepackage{booktabs}
\usepackage{tabularx}
\usepackage{bm}

\newcommand{\etc}{\textit{etc}}

\newcommand{\ourmethod}{AppTune}
\def\BibTeX{{\rm B\kern-.05em{\sc i\kern-.025em b}\kern-.08em
    T\kern-.1667em\lower.7ex\hbox{E}\kern-.125emX}}
\begin{document}

\author{%
\IEEEauthorblockN{%
    Weiming Zhang\textsuperscript{1},
    Chengyu Ma\textsuperscript{1},
    Yu Liu\textsuperscript{1},
    Peng Wang\textsuperscript{1},
    Fengkui Yang\textsuperscript{2,1}, and
    Ke Zhou\textsuperscript{1}}
\IEEEauthorblockA{%
    \textsuperscript{1}Huazhong University of Science and Technology, China
    \qquad
    \textsuperscript{2}Wuhan Dameng Database Co. Ltd\\
    \small\texttt{\{zwming, machengyu, liu\_yu, wangpeng, zhke\}@hust.edu.cn},
    \texttt{fkyang.hust@foxmail.com}}%
}

\title{AppTune: Beyond Workload-Centric File-System Tuning through Application Intent}

\maketitle

\begin{abstract}
File-system tuning plays a critical role in improving the performance of data-intensive applications that rely on file systems.
However, existing approaches are largely workload-centric. They optimize storage-level metrics such as IOPS, bandwidth, or latency under an observed I/O workload. This formulation can be misleading because storage-level improvements do not necessarily translate into higher transaction throughput or lower tail latency at the application level. 
We argue that file-system tuning should instead be application-centric, where the tuning objective is derived from the application’s performance intent and constrained by deployment safety requirements. However, building such a tuner is challenging because application objectives are often implicit, parameter effects vary across application contexts, and aggressive configurations may violate persistence or crash-consistency constraints. 
This paper presents AppTune, an application-centric
configuration tuner for the file-system stack. AppTune resolves a supported application objective from deployment evidence, reuses historical search states according to the objective and execution context, and checks candidates against explicit deployment rules before evaluation.
We implement AppTune on ext4/Linux and evaluate it with MySQL, RocksDB, and an enterprise graph workload. Relative to the default configuration, AppTune increases MySQL write-heavy throughput by 39.5\% and RocksDB throughput by 42.4\%, reduces MySQL read-only P95 latency by 59.4\%, and reduces graph completion time by 32.8\%.
\end{abstract}


\section{Introduction}

File systems form a foundational layer for data-intensive applications. Databases, key-value stores, and analytics systems rely on the file system to persist indexes, logs, checkpoints, and recovery state~\cite{mohan1992aries}. 
Parameters in the file system and the surrounding Linux I/O stack control mechanisms such as journaling, writeback, and I/O scheduling~\cite{ext4doc,cao2018towards}, and therefore affect application performance~\cite{hellerstein2007architecture, aws2026rdsfilesystem,jia2024supermap}.
However, I/O requests do not fully reveal their roles in application execution.
For example, a read may be on the critical path of a user query or part of background prefetching. Similarly, a write may be a durable log update or a delayed checkpoint. This semantic gap makes file-system tuning difficult. 
The same storage-side behavior can have different consequences for different applications.

\begin{figure}[t]
    \centering
    \includegraphics[width=0.96\linewidth]{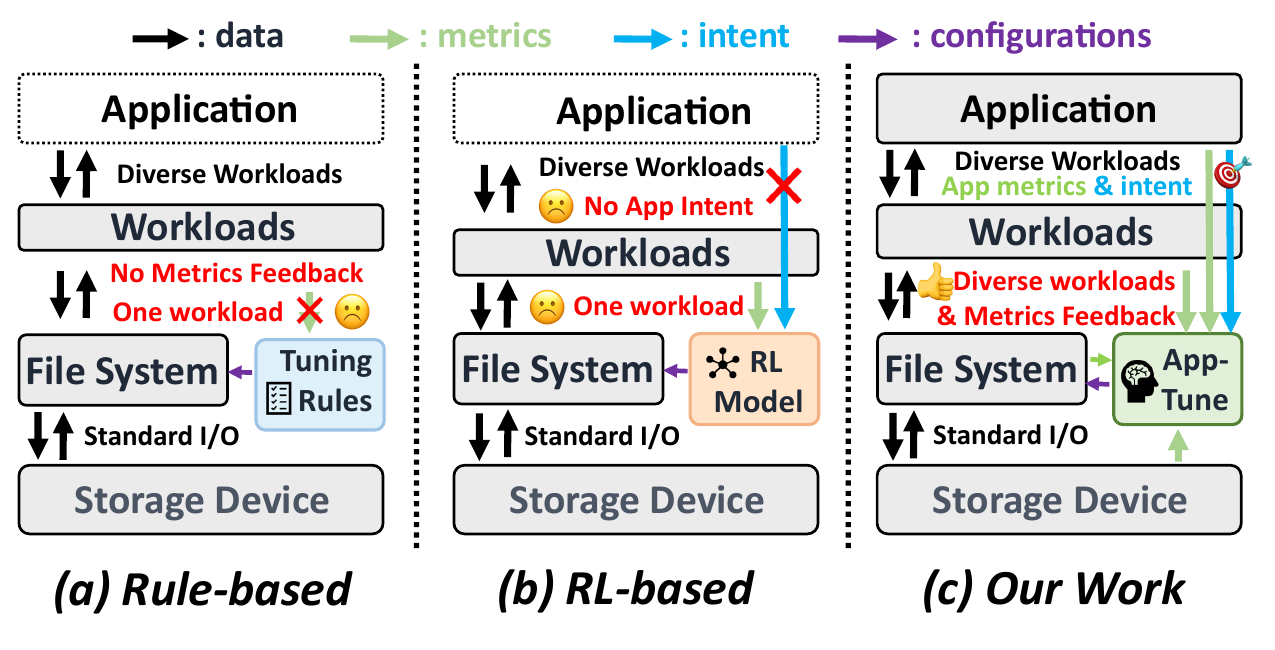}
    \vspace{-10pt}
    \caption{Illustrative comparison of tuning workflows. In (a), a rule-based tuner applies predefined rules to an individual workload without performance feedback. In (b), an RL-based tuner uses workload-level performance feedback without explicitly modeling application intent. In (c), \ourmethod~combines application intent with feedback from the application and storage stack to optimize application-specific goals across diverse workloads.}
    \vspace{-10pt}
    \label{fig:intro}
\end{figure}

Prior work has explored different strategies for configuration tuning, including rule-based and RL-based methods (Fig.~\ref{fig:intro}).
Rule-based methods~\cite{zhao2023automatic} select configurations by applying predefined rules to workload characteristics. RL-based methods~\cite{lu2022adsts,li2017capes} learn configuration-selection policies from performance feedback. A common workload-centric formulation of file-system tuning~\cite{cao2018towards,li2017capes,lu2022adsts,lyu2020sapphire,zhu2022magpie} uses storage-level features to characterize the observed I/O workload.
It evaluates configurations using storage-level metrics such as IOPS, bandwidth, or latency. When these metrics serve as the optimization objective,
application-level gains depend on how well they reflect
the application's performance goals.

This alignment is not guaranteed (see \S\ref{sec:app-goal}).
The same storage-level metric may have different implications for application performance depending on where the I/O occurs in the execution path.
For example, read latency can be largely hidden when data is fetched asynchronously in advance~\cite{devarajan2020hfetch, seelam2010masking}, but it can directly increase response time when a synchronous read lies on the critical path of a database transaction~\cite{huang2023art, haas2023modern}.
Similarly, delayed writeback can improve write throughput, but dirty-data flushing can interfere with synchronous persistence and inflate transaction tail latency~\cite{yang2015split, park2017ijournaling}.
As a result, a configuration that improves storage-level metrics can still degrade the application metric that users or operators actually care about.
This mismatch arises because the workload describes how an application accesses the file system, but does not by itself specify what the application seeks to optimize.

Our key insight is that \textbf{application intent provides the missing signal for aligning file-system tuning with application-level objectives}, as shown in Fig.~\ref{fig:intro}. The workload describes how an application accesses the file system, but it should not by itself define the tuning objective. Instead, the objective should be derived from the application’s performance intent, such as transaction throughput, tail latency, or job completion time. 
Under this view, storage-side metrics are useful evidence for explaining system behavior, but they are not the final optimization target. This reframing allows a tuner to account for the different roles that I/O requests play in application execution and to recommend configurations according to application-visible goals.

Moving from workload-centric to application-centric tuning raises three challenges. 
\textbf{Challenge 1 (C1): Application requirements may not directly specify a tuning objective.}
Application goals are often expressed through heterogeneous and incomplete signals, and similar I/O behavior may correspond to different objectives. For example, two write-intensive workloads may look similar to the storage stack, while one prioritizes tail latency and the other completion time. The tuner must therefore resolve these signals into a supported application-visible metric and optimization direction.
\textbf{Challenge 2 (C2). Parameter effects are application-dependent.}
The performance impact of a file-system parameter depends on the application and execution context. For example, a writeback policy that improves aggregate throughput may increase tail latency for synchronous database transactions. Thus, the tuner must account for both the application objective and the current execution context when selecting configurations and reusing historical search states.
\textbf{Challenge 3 (C3): High-performance configurations may violate deployment constraints.} 
Some aggressive configurations improve measured performance by delaying persistence, weakening ordering, or relaxing recovery behavior. These configurations may violate deployment-specific durability, crash-consistency, or administrator-defined requirements. Thus, the tuner must restrict evaluation and recommendations to configurations that satisfy the corresponding encoded rules.

To address these challenges, we design \ourmethod, an application-centric file-system tuning framework.
AppTune separates objective resolution, configuration search, and candidate validation.
For C1, \ourmethod~uses a structured objective-resolution module to normalize explicitly supplied objectives and map less structured deployment requirements to a supported application metric and optimization direction. In our prototype, an LLM-guided workload perception skill interprets these requirements, using workload characteristics, runtime metrics, and storage-side observations as execution context.
For C2, \ourmethod~performs application-conditioned configuration search. The resolved intent defines the optimization objective, while historical search states with the same objective and similar execution contexts initialize the search.
For C3, \ourmethod~integrates candidate validation into the search loop, rejecting or repairing configurations that violate encoded persistence, crash-consistency, or administrator rules before they are applied and evaluated. 
Together, these components allow \ourmethod~to optimize application-visible goals, adapt configurations to the current workload, and return configurations that satisfy the encoded deployment rules.

We implement \ourmethod~on ext4/Linux and evaluate it using MySQL, RocksDB, and an enterprise graph workload with different application objectives. The evaluation compares \ourmethod~with the default ext4 configuration, rule-based and RL-based tuners, and BO-App, a Bayesian optimizer that directly optimizes the application metric.
Compared with the default ext4 configuration, \ourmethod~increases throughput by 39.5\% on MySQL-W and 42.4\% on RocksDB. It reduces P95 latency by 59.4\% on MySQL-R and job completion time by 32.8\% on the enterprise graph workload. The historical-reuse ablation further shows that conditioning reuse on both application intent and execution context improves final configuration quality under a fixed evaluation budget. Candidate validation prevents configurations that violate the explicitly encoded deployment rules from being selected.

This paper makes three contributions. 
\begin{enumerate}
    \item We characterize, on ext4, how storage-level gains can diverge from application performance and how configuration effects vary across application contexts.
    \item We design \ourmethod, a configuration recommender that represents supported application objectives explicitly, selects historical search states by objective compatibility and context similarity, and checks candidates against encoded deployment rules before evaluation.
    \item We implement \ourmethod~and evaluate application performance, historical-state reuse and compliance with encoded deployment rules. A separate offline study evaluates structured objective resolution on 72 authored deployment descriptions. 
\end{enumerate}

\section{Background}

\subsection{File-System Tuning}

Modern file systems and the surrounding I/O stack expose configurable parameters that control buffering, writeback, synchronization, readahead, \etc. These parameters determine how data and metadata are cached, flushed, ordered, and issued to storage devices. File-system tuning aims to identify parameter configurations that improve system performance under a target execution condition.
Many existing tuning methods~\cite{cao2018towards, li2017capes, lu2022adsts, zhu2022magpie, rashid2023iopathtune} formulate this task around the observed I/O workload. They represent the workload using storage-visible features and optimize storage-side metrics such as IOPS, bandwidth, and latency. This formulation is practical because both workload features and storage metrics can be collected directly from the operating system or storage stack. 
Workload characteristics describe I/O behavior, while the
optimization objective determines how candidate
configurations are ranked.

\subsection{LLMs for System Configuration Reasoning}

Recent system-tuning methods have begun to use large language models to reason about system configurations from heterogeneous information sources, including manuals, logs, workload descriptions, runtime statistics, and operational knowledge~\cite{giannakouris2025lambda, egersdoerfer2025stellar, lao2023gptuner}.
This capability is useful for file-system tuning because application intent and runtime symptoms are often described in heterogeneous and weakly structured forms.
However, Large Language Models (LLMs) are not reliable enough to serve as standalone tuners. They may produce incomplete parameter choices, inconsistent reasoning, or unsafe configurations. Therefore, LLM-based reasoning should be combined with explicit search and safety validation to produce deployable configurations.

\subsection{Safety Constraints}

File-system tuning must preserve deployment safety because some parameters affect persistence, ordering, journaling, synchronization, and recovery behavior~\cite{mohan2018finding, chidambaram2013optimistic, ext4doc}. 
Aggressive configurations may improve benchmark performance by delaying flushes, batching durable writes, or weakening ordering guarantees. However, they can enlarge the crash-loss window and violate application durability requirements.
In practice, safe tuning must respect three types of constraints: file-system semantic constraints, application-level correctness requirements, and administrator-defined deployment policies. 
Therefore, a high-performance configuration is deployable only if it also satisfies the safety constraints required by the storage stack and the target application.

\section{Motivation}
\label{sec:motivation}

This section uses ext4-based application deployments to examine the limitations of workload-centric file-system tuning.
We compare storage-oriented and application-oriented configurations under MySQL and graph analytics workloads, and examine both storage-side and application-facing metrics. 
The results reveal three limitations: storage-level improvements may not translate into application-level gains, parameter effects vary across application contexts, and performance-optimal configurations may violate deployment constraints.

\subsection{Storage-Level Gains Can Miss Application Goals}
\label{sec:app-goal}

\begin{figure}
    \centering
    \includegraphics[width=0.98\linewidth]{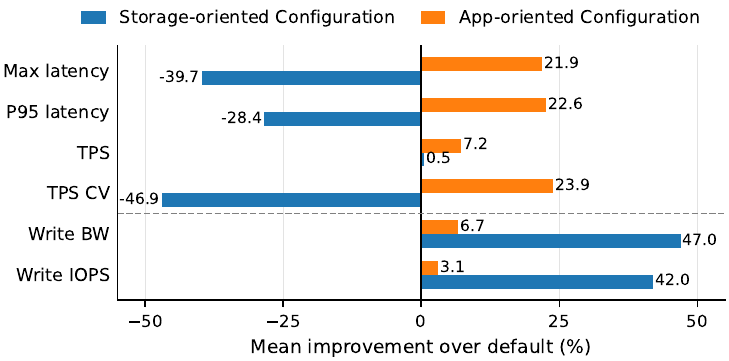}
    \vspace{-10pt}
    \caption{\textbf{Mean improvement over the default configuration for the MySQL write-intensive workload.} The upper and lower groups report application-level and storage-level metrics, respectively.}
    \vspace{-5pt}
    \label{fig:mot1}
\end{figure}

Workload-centric tuning commonly uses storage-side performance as the optimization signal.
Fig.~\ref{fig:mot1} shows that improvements in this signal do not necessarily translate into application-visible gains. The storage-oriented configuration improves write I/O operations per second (IOPS) by 41.95\%, but improves transactions per second (TPS) by only 0.5\% and worsens P95 latency by 28.4\%. By contrast, the application-oriented configuration improves TPS by 7.2\% and reduces P95 latency by 22.6\%. 
Thus, a configuration that appears favorable from the storage layer can be ineffective or even detrimental from the application's perspective.

This mismatch arises because database performance depends on the end-to-end transaction path rather than aggregate storage throughput alone.
Logging, synchronization, flushing, and checkpointing can dominate user-visible performance. 
Thus, storage-side gains alone do not indicate whether a configuration benefits the application.

\subsection{Parameter Effects Are Application-Dependent}
\label{sec:para-effect}

\begin{figure}
    \centering
    \includegraphics[width=0.98\linewidth]{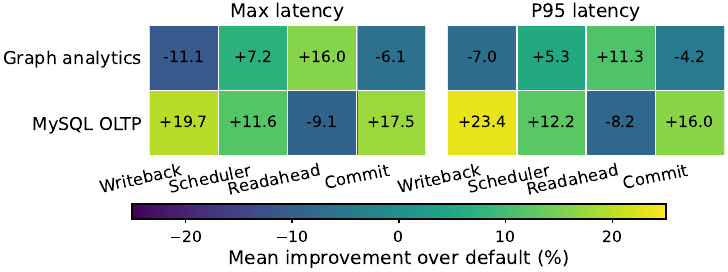}
    \vspace{-10pt}
    \caption{Max and P95 latency reduction over the default configuration under two applications. The x-axis denotes file-system parameter dimensions, and the y-axis denotes applications.}
    \vspace{-5pt}
    \label{fig:mot2}
\end{figure}

The effect of file-system parameters depends on the application context.
Fig.\ref{fig:mot2} compares four parameter dimensions under MySQL OLTP and graph-analytics workloads. The same parameter can produce opposite effects. Changing \texttt{writeback} reduces P95 latency by 23.4\% for MySQL, but increases it by 7.0\% for graph analytics. Conversely, changing \texttt{readahead} reduces P95 latency by 11.3\% for graph analytics, but increases it by 8.2\% for MySQL.

These differences arise because applications exercise different file-system mechanisms.
MySQL OLTP is sensitive to logging, synchronization, and flushing, whereas graph analytics depends more heavily on read locality, caching, and request scheduling.
Consequently, parameter effects cannot be characterized by a single workload-independent preference; tuning decisions must account for the application context in which the I/O workload is generated.

\subsection{High Performance Does Not Imply Deployability}

\begin{figure}
    \centering
    \includegraphics[width=0.58\linewidth]{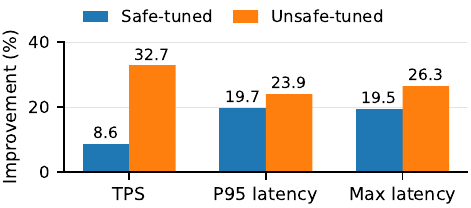}
    \vspace{-10pt}
    \caption{Mean performance improvement over the default configuration. Unsafe-tuned denotes a configuration that violates the deployment safety requirements considered in this study.}
    \vspace{-5pt}
    \label{fig:mot3}
\end{figure}

The configuration with the best measured performance may not be suitable for deployment.
Fig.\ref{fig:mot3} shows that the unsafe-tuned configuration improves TPS, P95 latency, and maximum latency by 32.7\%, 23.9\%, and 26.3\%, outperforming the safe-tuned configuration on all three metrics. 
A tuner that considers performance alone would therefore have no basis for excluding this configuration.

The performance gains arise from settings that relax persistence-related behavior, including disabled barriers, writeback data mode, long commit intervals, and aggressive dirty-page thresholds.
Such settings can enlarge the crash-loss window, alter persistence ordering, or delay journal commits beyond the requirements of durability-sensitive applications.
Performance optimization must therefore be constrained by explicit deployment requirements rather than treated as the sole selection criterion.

\section{Design}
\label{sec:design}

The motivation study above leads to three design goals for application-centric file-system tuning: aligning optimization with application objectives, conditioning configuration search on application context, and enforcing deployment constraints during search.

\subsection{Design Goals}

\ourmethod~follows three design goals.
\textbf{G1: Resolve an application-level objective.}
AppTune should preserve an explicitly supplied metric and map supported
deployment requirements to a measurable application objective.
\textbf{G2: Search under application context.}
\ourmethod~should use the inferred objective to determine what to optimize and the workload context to guide configuration search and reuse relevant historical tuning experience.
\textbf{G3: Ensure deployability.}
\ourmethod~should reject or repair configurations that violate persistence semantics, crash-consistency requirements, or administrator-defined policies before they are evaluated on the target system.

\begin{figure}[t]
    \centering
    \includegraphics[width=0.96\linewidth]{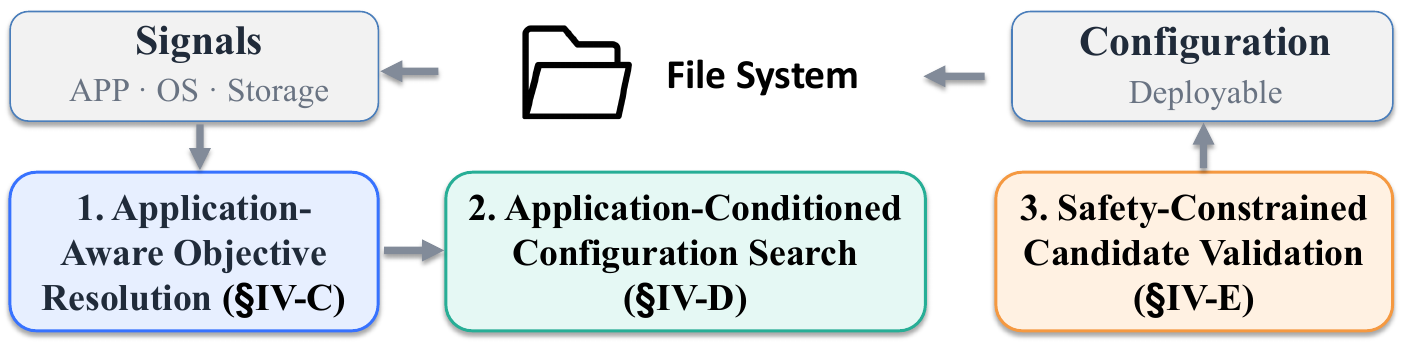}
    \vspace{-10pt}
    \caption{Overview of \ourmethod}
    \vspace{-10pt}
    \label{fig:overview}
\end{figure}

\subsection{Overview of \ourmethod}

Fig.~\ref{fig:overview} shows the overview of \ourmethod. 
Given application descriptions, runtime statistics, and storage-side observations, \ourmethod~recommends a deployable file-system configuration through three stages.
First, it infers the application intent and maps it to a measurable application-level objective.
Second, it searches for parameter configurations using the inferred objective to evaluate candidates and the workload context to reuse relevant historical tuning states.
Third, it validates each candidate against explicit safety constraints before applying and evaluating it on the target system.
This workflow separates three concerns in file-system tuning: what to optimize, how to search under the current application context, and whether a candidate is deployable.

\subsection{Application-Aware Objective Resolution}
\label{sec:objective-resolution}

\ourmethod~first resolves the application-visible objective that will guide configuration search. The purpose of this stage is not to infer an arbitrary user preference, but to translate available deployment evidence into a concrete and measurable objective that can be consumed by the optimizer. Such evidence may include application semantics, high-level deployment goals, runtime behavior, and storage-side observations.

Storage-side behavior alone is insufficient for this task. Two workloads may exhibit similar I/O characteristics while exposing different application-level objectives. For example, two write-intensive workloads may generate similar write bandwidth and IOPS, while one is an online database that prioritizes request tail latency and the other is a batch application that prioritizes job completion time. Therefore, the optimization objective cannot be derived solely from the observed I/O workload.

A deployment may expose its objective at different levels of specificity. When the operator directly specifies a measurable objective, such as maximizing transaction throughput or minimizing P95 request latency, \ourmethod~preserves this objective and only normalizes it into the internal representation used by the tuner. No semantic inference is required in this case. In other deployments, the goal may be underspecified. For example, an operator may describe an application as latency-sensitive, while runtime observations indicate request stalls and storage counters simultaneously show high throughput. None of these signals alone identifies the metric that should drive configuration search. \ourmethod~therefore resolves the objective by jointly interpreting
application semantics and observations from the execution stack.

\begin{table}[t]
\centering
\caption{Structured context used for application-objective
resolution. The context may include high-level deployment goals,
but does not require the final optimization metric to be explicitly
specified.}
\vspace{-5pt}
\label{tab:intent-context}
\begin{tabular}{p{0.14\columnwidth}
                p{0.18\columnwidth}
                p{0.58\columnwidth}}
\toprule
Component & Source & Representative Signals \\
\midrule

$x_{\mathrm{app}}$
&
Application
&
Application type, workload description, operation semantics,
service characteristics, and high-level deployment goals or SLO
descriptions when available.
\\

$x_{\mathrm{runtime}}$
&
Runtime
&
Throughput, request latency, tail latency, completion progress,
queueing behavior, and other application-visible runtime
statistics.
\\

$x_{\mathrm{storage}}$
&
Storage stack
&
IOPS, bandwidth, read/write ratio, queue depth, I/O size,
and storage latency.
\\

\bottomrule
\end{tabular}
\vspace{-10pt}
\end{table}

To represent the evidence available to objective resolution,
\ourmethod~constructs a structured execution context from three
sources:
\[
x =
[x_{\mathrm{app}},
 x_{\mathrm{runtime}},
 x_{\mathrm{storage}}].
\]
Here, $x_{\mathrm{app}}$ describes application semantics and
high-level deployment information, $x_{\mathrm{runtime}}$ captures
application-visible runtime behavior, and $x_{\mathrm{storage}}$
captures observations from the file-system and storage stack.
Historical tuning cases and file-system knowledge are treated as
auxiliary semantic evidence rather than runtime measurements.
Table~\ref{tab:intent-context} summarizes the representative signals
in each component.

The objective-resolution module follows a structured
Sense--Organize--Resolve procedure. It first collects the available application, runtime, and storage signals, organizes them into the predefined context $x$, and then resolves the application objective using their combined evidence. We model this process as
$
z = f_{\mathrm{intent}}(x),
$
where $z \in \mathcal{Z}$ and $\mathcal{Z}$ is a predefined set of application objectives supported by the tuner. Each $z$ specifies both an application-visible metric and its optimization direction, e.g., maximizing transaction throughput, minimizing P95 request latency, or minimizing job completion time.

When the deployment specifies one of these measurable objectives, $f_{\mathrm{intent}}$ simply validates and normalizes the objective. Otherwise, it resolves $z$ from the structured context $x$.

\textbf{Why an LLM?}
When no executable objective is specified, objective resolution requires interpreting deployment language. I/O statistics alone do not encode application priorities. Lexical rules depend on predefined expressions and priority patterns, while workload-specific classifiers require labeled data. An LLM uses pretrained language knowledge to interpret paraphrased requirements and contextual priorities without workload-specific training. We use this capability to map deployment requirements to a supported metric and optimization direction, with runtime and storage observations providing context. The LLM only resolves $z$; configuration search is performed by the black-box optimizer in Sec.~\ref{sec:conditioned-search}.

Given the resolved application objective $z$, \ourmethod~defines the configuration-evaluation objective as $O(c \mid x,z)$, where $c$ is a candidate file-system configuration. The objective measures the application-visible metric specified by $z$ under the current execution context $x$ and optimizes it in the corresponding direction. Storage-side metrics therefore serve as evidence for understanding the execution context and for matching related historical states; they are not the final optimization target. The optimization target remains the application-visible metric specified by $z$.

The controlled study in Sec.~\ref{sec:intent72} evaluates a structured resolution interface. Its status and constraint fields allow us to measure abstention and extraction of stated requirements. These output checks do not evaluate how the running tuner handles unresolved objectives or enforces extracted constraints.

\begin{figure}[t]
    \centering
    \includegraphics[width=0.96\linewidth]{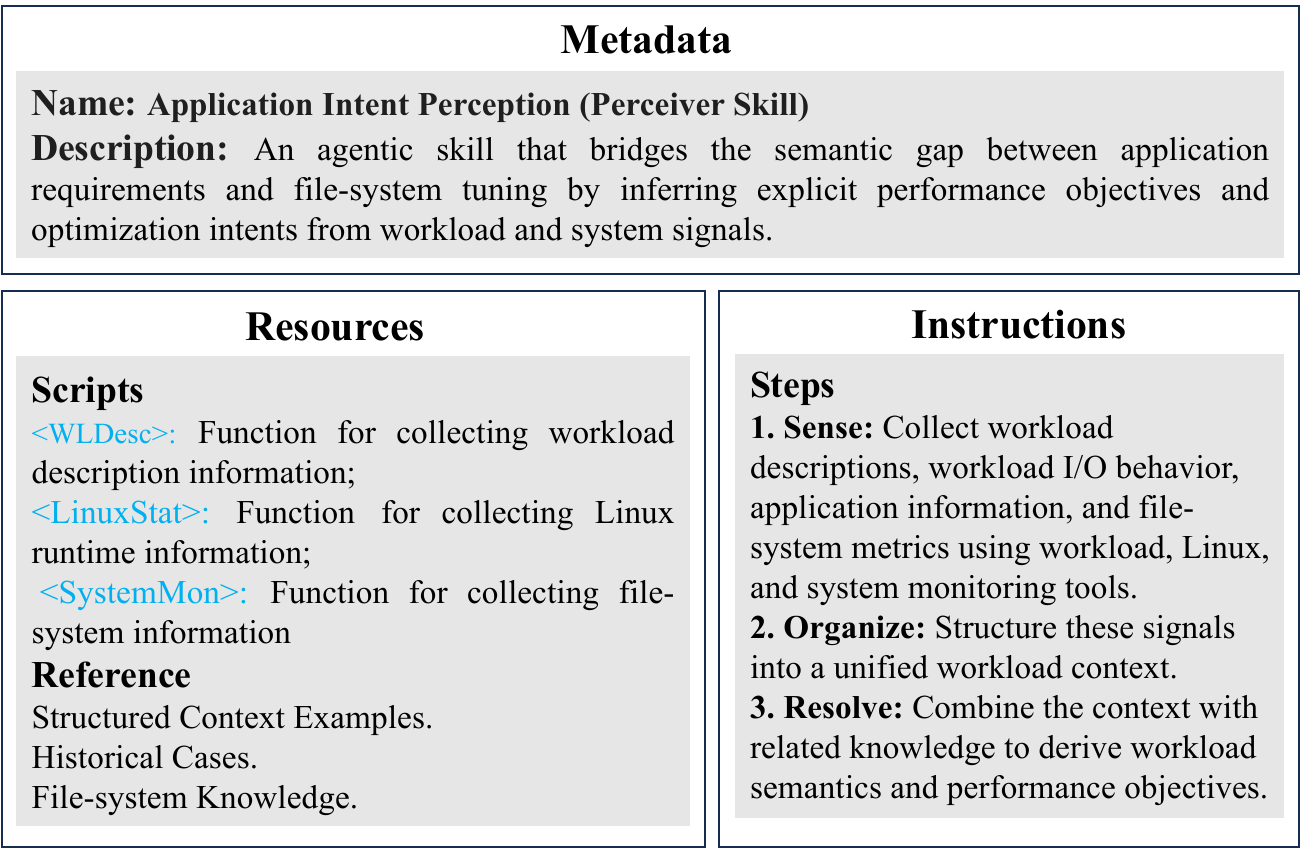}
    \vspace{-10pt}
    \caption{Application Intent Perception. Runtime and application signals are organized into a structured context and mapped to an application-level optimization intent.}
    \vspace{-10pt}
    \label{fig:intent}
\end{figure}

\subsection{Application-Conditioned Configuration Search}
\label{sec:conditioned-search}

After inferring the application intent, \ourmethod~searches for file-system parameter configurations that improve the corresponding application objective. As shown in Sec.~\ref{sec:motivation}, the effect of a parameter configuration depends on the execution context, making a single context-independent search policy insufficient across workloads. \ourmethod~therefore separates two roles: the inferred intent $z$ determines what objective to optimize, while the execution context $x$ determines which historical tuning experience is relevant to the current execution.

Given intent $z$ and context $x$, \ourmethod~uses $z$ to select the application-aware objective and uses $x$ to match the current workload with relevant historical search states.

\ourmethod~organizes historical tuning states hierarchically. It first partitions historical workloads by application intent, so that search states are not reused across workloads with different optimization objectives. Within each intent group, the structured context is mapped to a normalized matching vector $\phi(x)$, which concatenates numerical runtime and storage features with encoded categorical workload attributes.
Numerical features comprise application throughput, P95 latency, IOPS, bandwidth, read fraction, mean I/O size, and mean queue depth, measured under the default configuration. Features are standardized using historical contexts, with zero-variance dimensions set to zero; workload families are one-hot encoded. Within each intent group, we use average-linkage clustering with cosine distance and a distance threshold of 0.2.

For two workload contexts $\mathbf{x}_i$ and $\mathbf{x}_j$, their similarity is measured using cosine similarity:
\[
S(x_i,x_j)
=
\frac{
\phi(x_i)^\top \phi(x_j)
}{
\|\phi(x_i)\|_2 \, \|\phi(x_j)\|_2
}.
\]

Historical contexts within each intent group are clustered using this representation. For a new execution context $x$, \ourmethod~selects the cluster whose centroid is most similar to $\phi(x)$. This two-level matching policy restricts transfer to workloads sharing the same optimization intent while favoring historical states collected under similar execution contexts.

Let $\mathcal{H}_k$ denote the matched historical-state cluster. \ourmethod~then solves the constrained configuration optimization problem:
\[
\mathbf{c}^{*}
=
\arg\max_{\mathbf{c}\in\mathcal{C}_{\mathrm{safe}}}
\mathcal{O}(\mathbf{c}\mid x,z),
\]
where $\mathbf{c}$ is a candidate configuration, $\mathcal{C}_{\mathrm{safe}}$ denotes the set of configurations satisfying the deployment constraints, and $\mathcal{O}$ is the application-aware objective determined by $z$. Objectives to be minimized, such as tail latency, are converted to an equivalent maximization form. The matched cluster $\mathcal{H}_k$ provides the historical search state used to initialize the optimization for the current context.

Our prototype instantiates the configuration search with Differential Evolution (DE)~\cite{price2013differential}, as shown in Algorithm~\ref{alg:de_tuning}. 
We use DE/rand/1/bin with a population size of 10, a mutation factor of 0.5, and a crossover probability of 0.9. Each search allows at most 50 evaluation attempts, including initialization and historical-state reevaluation.
The algorithm initializes the population from the matched historical state and safe samples and evaluates it under the current context and intent (Lines~1--2). It then generates DE trials, validates and repairs them before evaluation, and updates the population with improved candidates under the fixed budget (Lines~3--13). Finally, it returns the best evaluated configuration and stores the updated search state for future reuse (Lines~14--17). DE provides derivative-free search over bounded configuration spaces, while the overall design is not tied to a specific black-box optimizer. To support mixed configurations, numerical parameters are normalized to bounded ranges, while categorical parameters are encoded as discrete identifiers and projected back to valid system values after mutation and crossover.

The safety constraint $\mathcal{C}_{\mathrm{safe}}$ is enforced operationally by the validator: every generated candidate is checked before it is applied to the target system, and a violating candidate is rejected or repaired before performance evaluation.

Each historical cluster stores a DE population and its elite configurations. Given the matched cluster $H_k$, \ourmethod~retains the stored population members that satisfy the current deployment rules and fills any remaining slots with newly sampled safe configurations, yielding a population of size $N$. If $H_k=\emptyset$, all population members are newly sampled. Every initial configuration is evaluated on the current workload; historical scores are not reused as current fitness values.

The search uses a budget of $B \ge N$ configuration-evaluation attempts. Each evaluator invocation applies a candidate and measures $O(\mathbf{c}\mid\mathbf{x},z)$, consuming one budget unit. This includes initial evaluations, repeated evaluations, and failed attempts. Validation, repair, and comparisons of recorded scores do not consume the budget. Failed or timed-out evaluations receive a score of $-\infty$ and are ineligible for recommendation. The search stops when the evaluation budget is exhausted or when a full pass over the population produces no candidate for evaluation. The best successfully evaluated configuration is returned, and the updated search state is stored with the current context and intent. If no evaluation succeeds, no configuration is recommended.

\begin{algorithm}[t]
\caption{Application-Conditioned DE Tuning}
\label{alg:de_tuning}
\begin{algorithmic}[1]
\REQUIRE Context $\mathbf{x}$, intent $z$, history $H_k$,
safe space $\mathcal{C}_{\mathrm{safe}}$, objective $\mathcal{O}$,
population size $N$, budget $B \ge N$
\ENSURE Best evaluated configuration, or $\bot$

\STATE $\mathcal{P} \gets
\operatorname{Initialize}(H_k,\mathcal{C}_{\mathrm{safe}},N)$
\STATE Evaluate $\mathcal{P}$ on $(\mathbf{x},z)$
to obtain $\{s_i\}_{i=1}^{N}$; $b \gets N$

\WHILE{$b < B$}
    \STATE $b_0 \gets b$
    \FOR{$i=1$ to $N$}
        \STATE \textbf{if} $b=B$ \textbf{then break}
        \STATE Generate DE trial $\mathbf{u}_i$
        by mutation and crossover
        \STATE Project $\mathbf{u}_i$, validate,
        and repair if possible
        \IF{$\mathbf{u}_i \in \mathcal{C}_{\mathrm{safe}}$}
            \STATE $b \gets b+1$;
            $s_u \gets \operatorname{Evaluate}
            (\mathbf{u}_i\mid\mathbf{x},z)$
            \STATE \textbf{if} $s_u>s_i$ \textbf{then}
            $(\mathbf{c}_i,s_i)\gets(\mathbf{u}_i,s_u)$
        \ENDIF
    \ENDFOR
    \STATE \textbf{if} $b=b_0$ \textbf{then break}
\ENDWHILE

\STATE $j \gets \arg\max_{1\le i\le N} s_i$
\STATE \textbf{if} $s_j=-\infty$ \textbf{then return} $\bot$
\STATE Save successful population members and elites
with $(\mathbf{x},z)$
\STATE Return $\mathbf{c}_j$
\end{algorithmic}
\end{algorithm}

\subsection{Safety-Constrained Candidate Validation}

Application-centric tuning must return configurations that are both effective and deployable. Some configurations can improve throughput or latency by delaying persistence, weakening ordering, or relaxing recovery behavior. However, such configurations may violate durability, crash-consistency, or administrator-defined policies. 
In this work, a configuration is considered safety-compliant if it satisfies the explicit persistence, crash-consistency, application-level correctness, and deployment policies specified for the target system. 
\ourmethod~therefore treats these requirements as hard feasibility constraints rather than soft performance penalties.

Let $\mathcal{C}$ denote the original configuration space. \ourmethod~defines a set of explicit safety rules $\mathcal{R}$ and restricts configuration search to the subset that satisfies all rules.
The validator combines three classes of hard constraints that constitute the safety model used by \ourmethod.
\textit{File-system semantic rules} constrain parameters that affect persistence, write ordering, journaling, synchronization, and recovery behavior.

\textit{Application-level rules} encode durability and correctness requirements imposed by the target application, such as requiring durable write ordering for database workloads.
\textit{Administrator-defined rules} specify deployment policies, forbidden settings, and permitted parameter ranges.
For example, the validator can forbid disabling write barriers when durable ordering is required, bound journal commit intervals, and restrict dirty-page thresholds to administrator-approved ranges.
For a candidate configuration $\mathbf{c}$, we define the validator as
\[
V(\mathbf{c};\mathcal{R})
=
\prod_{r\in\mathcal{R}} r(\mathbf{c}),
\]
where each rule $r(\mathbf{c})\in\{0,1\}$ indicates whether $\mathbf{c}$ satisfies one explicit safety requirement. A candidate is valid only when all applicable rules are satisfied.
The corresponding safety-compliant configuration space is
\[
\mathcal{C}_{\mathrm{safe}}
=
\left\{
\mathbf{c}\in\mathcal{C}
\;\middle|\;
V(\mathbf{c};\mathcal{R})=1
\right\}.
\]

The validator is integrated directly into the search loop. Constraints that can be determined statically, such as forbidden values or parameter ranges, are used to reduce the search domain before optimization. Each generated candidate is then validated again before it is applied to the target system and evaluated.
If a violation has a deterministic rule-defined correction, the candidate is repaired to the nearest valid setting; otherwise, it is rejected and the optimizer generates another candidate.
As a result, configurations that violate the encoded constraints are not benchmarked, admitted into the optimizer's elite state, or returned as recommendations.
The validator enforces only explicitly encoded constraints and does not claim to provide a complete specification of all possible file-system failure modes.
This design prevents performance improvements from overriding the deployment requirements captured by the safety model.

\section{Experiment}

\begin{table}[t]
\centering
\small
\setlength{\tabcolsep}{4pt}
\caption{Search domains for the main experiments. Deployment rules further restrict admissible values.}
\vspace{-5pt}
\label{tab:knobs}
\begin{tabular}{@{}ll@{}}
\toprule
Parameter & Search domain \\
\midrule
\multicolumn{2}{@{}l}{\textit{ext4 mount options}} \\
\texttt{commit} (s)
& $[1,5]$ \\
\texttt{atime\_mode}
& \{\texttt{noatime}, \texttt{relatime}\} \\
\midrule
\multicolumn{2}{@{}l}{\textit{Linux VM parameters (\texttt{vm.} prefix)}} \\
\texttt{dirty\_background\_ratio} (\%)
& $[1,10]$ \\
\texttt{dirty\_ratio} (\%)
& $[5,20]$ \\
\texttt{dirty\_expire\_centisecs}
& $[100,3000]$ \\
\texttt{dirty\_writeback\_centisecs}
& $[100,500]$ \\
\midrule
\multicolumn{2}{@{}l}{\textit{Block-queue parameters}} \\
\texttt{read\_ahead\_kb} (KiB)
& $[16,512]$ \\
\texttt{scheduler}
& \{\texttt{mq-deadline}, \texttt{none}\} \\
\texttt{nr\_requests}
& $[32,256]$ \\
\texttt{rq\_affinity}
& $\{0,1,2\}$ \\
\bottomrule
\end{tabular}
\vspace{-10pt}
\end{table}

This section evaluates whether \ourmethod~provides effective, context-aware, and deployable file-system tuning. The evaluation answers five questions.

\textbf{Q1: Does \ourmethod~improve application-level performance?} We compare \ourmethod~with storage-oriented and workload-centric tuning on MySQL and RocksDB (\S\ref{sec:end-to-end-performance}). 

\textbf{Q2: Can objective resolution recover specified targets and constraints?}
We compare a lexical parser and an LLM resolver on 72 authored descriptions, including cases requiring abstention. A separate MySQL-R experiment measures the effect of objective selection on tuning quality (\S\ref{sec:intent72}).

\textbf{Q3: Does application-conditioned reuse improve search quality and efficiency?}
We evaluate how intent-aware and context-similarity-based historical
reuse affects final recommendation quality and search progress
under the same per-episode evaluation budget (\S\ref{sec:application-conditioned-search}).

\textbf{Q4: Does safety validation prevent constraint-violating recommendations?}
We test whether \ourmethod~rejects configurations that improve benchmark performance but violate the persistence, crash-consistency, or deployment constraints encoded by the validator
(\S\ref{sec:safety-validation}).

\textbf{Q5: What are the runtime cost and robustness of \ourmethod?}
We measure LLM inference overhead and tuning cost, and validate recommended configurations with longer-running and crash/recovery experiments
(\S\ref{sec:overhead-robustness}).

\subsection{Experimental Setup}

\textbf{Platform and protocol.}
We evaluate \ourmethod~on a dedicated Ubuntu 20.04.6 server with a 4-core CPU, 32~GiB memory, and a 512~GiB Samsung SSD.
The controller and resolver run in user space, off the I/O path.
The resolver accesses an internally deployed DeepSeek-V4 model~\cite{deepseek2026v4preview} outside the server through a private API.
All tuners share the search space and a budget of at most 50 evaluation attempts per run, including initialization, historical reevaluation, and failed attempts.
We use three independent tuning seeds and three independent validation runs per recommendation.
Latency percentiles are computed per validation run before averaging.
For each seed, let $\bar{m}_{\mathrm{tuned}}$ and $\bar{m}_{\mathrm{default}}$ denote the mean tuned and matched default measurements.
Improvement is $100(\bar{m}_{\mathrm{tuned}}/\bar{m}_{\mathrm{default}}-1)\%$ for maximization and
$100(1-\bar{m}_{\mathrm{tuned}}/\bar{m}_{\mathrm{default}})\%$
for minimization.
We report the mean improvement across seeds, with error bars showing the standard deviation; positive values indicate better performance.

\textbf{Applications and workloads.}
For MySQL, we use Sysbench OLTP write-heavy, read-only, and read-write workloads on 150 tables, each containing 800,000 rows, totaling 120 million rows. The read-only workload disables range queries. For RocksDB, we use \texttt{db\_bench} with concurrent reads and writes on a large key-value dataset of comparable scale and concurrency. An internal enterprise graph-analytics batch workload targets job completion time, with processing throughput and tail latency reported as secondary metrics. Benchmarks use 64 threads unless otherwise stated. Each candidate is evaluated for 600~s after a 20~s warm-up, with metrics reported every second. Final recommendations are evaluated in 30-minute runs to assess delayed writeback effects and sustained performance stability.

\textbf{Tuned parameters.}
All methods share the parameter domains in Table~\ref{tab:knobs}.
We apply ext4, VM, and block-queue settings through remounts, \texttt{sysctl}, and \texttt{sysfs}, respectively.
Candidates are projected to the specified domains and checked for device support and encoded constraints, including $\texttt{dirty\_background\_ratio}<\texttt{dirty\_ratio}$.
The main experiments exclude \texttt{data=writeback}, \texttt{nobarrier}, and \texttt{journal\_async\_commit}. These options are introduced only in the safety ablation to test candidate rejection.

\textbf{Baselines.}
We compare \ourmethod~with four tuning baselines in the same ext4/Linux configuration space.
\textsc{Default} uses the default configuration.
\textsc{Rule-based} applies fixed expert rules to workload and storage observations, targeting metrics such as IOPS or bandwidth.
\textsc{RL-based} adapts TD3 from ADSTS~\cite{lu2022adsts}, using these observations as states, configurations as actions, and storage metrics as rewards.
\textsc{BO-App} directly optimizes the application metric via Bayesian optimization, without LLM-based objective resolution or historical reuse.

\subsection{End-to-End Application Performance}
\label{sec:end-to-end-performance}

\begin{figure}[t]
    \centering
    \includegraphics[width=\linewidth]{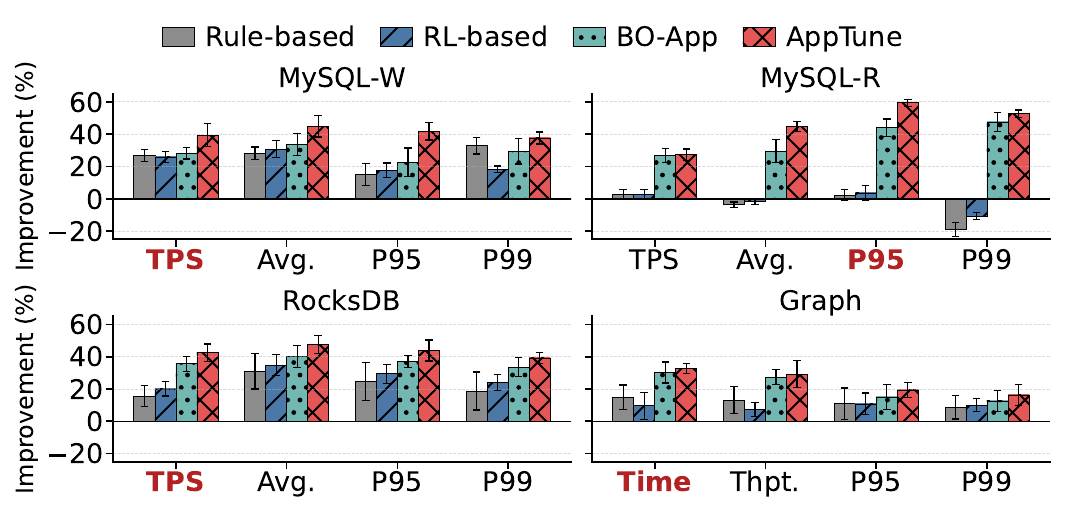}
    \vspace{-15pt}
    \caption{End-to-end application performance improvement over default ext4. Bold red metric labels indicate the primary optimization objective of each workload. Higher values indicate better performance. Bars show mean improvements across three independent tuning seeds; error bars indicate standard deviations across seeds.}
    \vspace{-10pt}
    \label{fig:end-to-end}
\end{figure}

Fig.~\ref{fig:end-to-end} compares \ourmethod~with Rule-based, RL-based, and BO-App relative to default ext4. The primary objectives, highlighted by bold red metric labels, are TPS for MySQL-W and RocksDB mixed, P95 latency for MySQL-R, and completion time for graph analytics. Secondary metrics check for performance regressions.

\ourmethod~increases MySQL-W TPS by 39.5\%, exceeding BO-App by 11.3 percentage points. For MySQL-R, it reduces P95 latency by 59.4\%, compared with 44.1\% for BO-App and 2.4--3.7\% for the storage-oriented baselines. It increases RocksDB TPS by 42.4\% and reduces graph completion time by 32.8\%, versus 35.6\% and 30.2\% for BO-App, respectively. Secondary gains include 27.3\% higher MySQL-R TPS and 29.1\% higher graph throughput.

Under the same evaluation budget, \ourmethod~achieves the largest mean improvement on the primary objective across all four workloads, outperforming both storage-oriented baselines and \textsc{BO-App}.
These results demonstrate the effectiveness of \ourmethod's application-centric configuration search in improving throughput, tail latency, and completion time according to each application's performance goal.

\subsection{Application-Objective Resolution}
\label{sec:intent72}

\textbf{Overall resolution.}
We compare the lexical parser \textsc{Rule} with saved \ourmethod~responses from API alias \texttt{Deepseek V4} on 72 English descriptions (54 resolvable, 18 requiring abstention). \textsc{Rule} matches metric phrases, explicit priorities, and constraint patterns without application names or runtime telemetry. \emph{Target binding} checks resolved status, category, metric, and direction; \emph{abstention status} checks status alone. \emph{Objective decision} combines their correct counts. \emph{Constraint match} and \emph{contract match} require exact matches of the constraint map and all five fields, respectively, including abstentions; evidence and reasons are unscored.
Table~\ref{tab:intent72-overall} reports 72/72 contract matches for \ourmethod, versus 4/72 for \textsc{Rule}. \textsc{Rule} resolves objective decisions in 31/72 cases and matches constraints in 10/72.
These results demonstrate that \ourmethod~more accurately resolves application objectives and extracts constraints than the fixed lexical baseline on this set.

\begin{table}[t]
\centering
\caption{Resolution on the 72-case holdout.
Entries report correct/eligible cases (percentage).}
\vspace{-5pt}
\label{tab:intent72-overall}
\small
\setlength{\tabcolsep}{3pt}
\begin{tabular}{@{}lcc@{}}
\toprule
Metric & Rule & AppTune \\
\midrule
Target binding & 14/54 (25.9\%) & 54/54 (100\%) \\
Abstention status & 17/18 (94.4\%) & 18/18 (100\%) \\
Objective decision & 31/72 (43.1\%) & 72/72 (100\%) \\
Constraint match & 10/72 (13.9\%) & 72/72 (100\%) \\
Contract match & 4/72 (5.6\%) & 72/72 (100\%) \\
\bottomrule
\end{tabular}
\vspace{-5pt}
\end{table}

\textbf{Resolution by stratum.}
Descriptions and labels were authored against the output interface without access to evaluated prompts or predictions, then frozen before inference. Each of six metric bindings has nine resolvable cases: transaction and operation throughput, P95 and P99 latency, job completion time, and throughput coefficient of variation. All descriptions explicitly require synchronous durability and enabled write barriers; some add numeric bounds.
Table~\ref{tab:intent72-strata} reports 12/12 contract matches for \ourmethod~in every stratum. Only 8 of \textsc{Rule}'s 17 correct abstentions preserve both safety settings, without necessarily matching the full constraint map.
These results show that \ourmethod~correctly handles objective decisions and stated constraints across the tested strata.

\begin{table}[t]
\centering
\caption{Full-contract matches across six strata (12 cases each).
All five fields are checked, including for abstentions.}
\vspace{-5pt}
\label{tab:intent72-strata}
\small
\setlength{\tabcolsep}{4pt}
\begin{tabular}{@{}lrr@{}}
\toprule
Stratum & Rule & AppTune \\
\midrule
Explicit objectives & 2/12 & 12/12 \\
Semantic paraphrases & 0/12 & 12/12 \\
Diagnostic distractors & 1/12 & 12/12 \\
Additional hard constraints & 0/12 & 12/12 \\
Insufficient/unsupported goals & 1/12 & 12/12 \\
Conflicts and explicit priority & 0/12 & 12/12 \\
\midrule
All cases & 4/72 & 72/72 \\
\bottomrule
\end{tabular}
\vspace{-10pt}
\end{table}

\textbf{Impact of objective selection.}
We compare P95 minimization and TPS maximization on MySQL-R, whose primary objective is P95 latency reduction. Both searches use three paired tuning seeds with identical initial populations within each pair and no historical reuse.
Relative to default ext4 (Table~\ref{tab:intent72-impact}), P95 minimization reduces P95 latency by 27.9\%. TPS maximization increases throughput by 37.2\% but raises P95 latency by 12.7\%.
These results show that optimizing an application-level metric can still degrade the application's primary objective. They support \ourmethod's design of aligning configuration search with the application's performance goal.

\begin{table}[t]
\centering
\caption{Effect of the optimized metric on MySQL-R's primary objective, P95 latency reduction. Gains are relative to default ext4; bold entries indicate the primary metric.}
\vspace{-5pt}
\label{tab:intent72-impact}
\small
\setlength{\tabcolsep}{5pt}
\begin{tabular}{@{}lrr@{}}
\toprule
Metric optimized
& \shortstack{P95 reduction(\%)}
& \shortstack{TPS gain(\%)} \\
\midrule
Minimize P95 latency
& $\bm{27.9 \pm 2.3}$
& $20.6 \pm 1.8$ \\
Maximize TPS
& $\bm{-12.7 \pm 2.1}$
& $37.2 \pm 2.7$ \\
\bottomrule
\end{tabular}
\vspace{-10pt}
\end{table}

\subsection{Application-Conditioned Configuration Search}
\label{sec:application-conditioned-search}

\begin{figure}[t]
    \centering
    \includegraphics[width=0.96\linewidth]{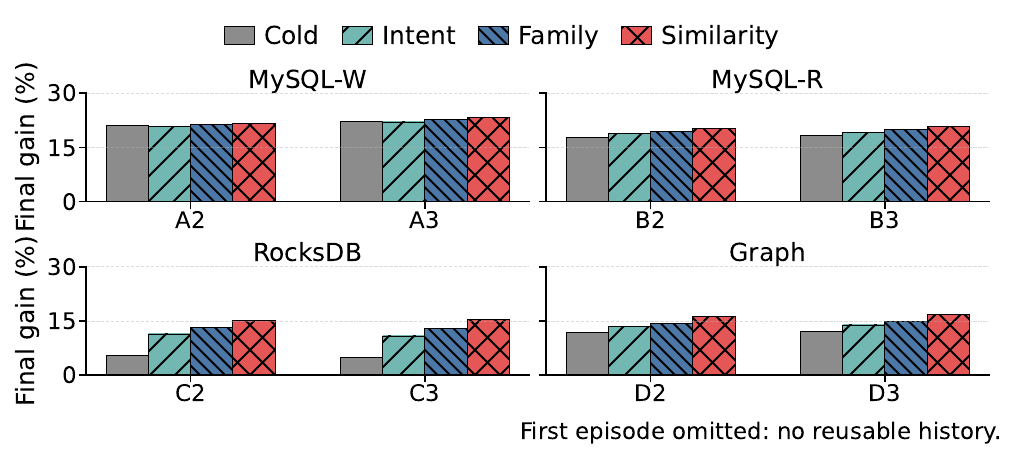}
    \vspace{-10pt}
    \caption{Final improvement over default on each workload's primary objective under a fixed candidate budget. A--D denote MySQL-W, MySQL-R, RocksDB mixed, and enterprise graph analytics, respectively, and 1--3 denote successive tuning episodes. First episodes are omitted because no history is available.}
    \vspace{-10pt}
    \label{fig:exp2-final-quality}
\end{figure}

\textbf{Final search quality.}
All variants share the application objective, safe search space, optimizer, and evaluation budget, differing only in historical reuse. \textsc{Cold} uses no history; \textsc{Intent} and \textsc{Family} match by intent and workload family, respectively; \textsc{Similarity} filters by intent before selecting states by context similarity. 
Fig.~\ref{fig:exp2-final-quality} shows that \textsc{Similarity} achieves the highest reported final gain in every episode. On C3, throughput improvement over default increases from 4.9\% with \textsc{Cold} to 15.3\% with \textsc{Similarity}.
The benefits on MySQL-W indicate that reuse gains vary across workloads. These results support combining intent and context similarity rather than matching intent or workload family alone to improve final configuration quality under a fixed budget.

\begin{figure}[t]
    \centering
    \includegraphics[width=0.96\linewidth]{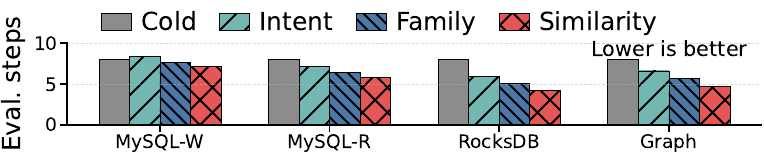}
    \vspace{-10pt}
    \caption{Candidate evaluations required to reach each method's own final improvement. Lower values indicate faster adaptation.}
    \vspace{-10pt}
    \label{fig:exp2-adaptation-speed}
\end{figure}

\textbf{Adaptation speed.}
We measure the evaluations needed to reach each run's final gain, averaged over ten runs per method and workload.
Fig.~\ref{fig:exp2-adaptation-speed} shows that \textsc{Similarity} requires 7.1 evaluations on MySQL-W versus 8.0 for \textsc{Cold}, and 4.2--5.8 on the other workloads.
Together with the final-quality results, these measurements support better configurations and faster progress toward each run's own final gain with \textsc{Similarity}.

\subsection{Safety-Constrained Candidate Validation}
\label{sec:safety-validation}

\begin{figure}[t]
    \centering
    \includegraphics[width=0.76\linewidth]{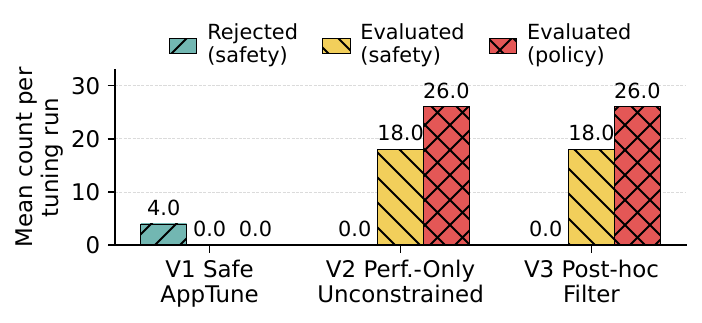}
    \vspace{-10pt}
    \caption{Candidate rejection and constraint-violating evaluations during search. Bars show mean counts per tuning run. Rejected safety counts candidates rejected before evaluation after any attempted repair. Evaluated safety and Evaluated policy count violations in evaluated configurations; policy violations take precedence to avoid double counting.}
    \vspace{-10pt}
    \label{fig:exp3-safety-statistics}
\end{figure}

\textbf{Constraint violations.}
We test durability-sensitive MySQL-W in an expanded search space that includes constraint-violating settings. All variants optimize the same objective with at most 50 evaluation attempts per run. \textsc{Perf.-Only} and \textsc{Post-hoc} search unconstrained; the latter filters evaluated configurations at final selection. Policy violations break static deployment rules; safety violations break other encoded persistence, consistency, or recovery rules. Overlaps count only as policy violations.
Fig.~\ref{fig:exp3-safety-statistics} reports mean counts over 10 independent tuning runs. \textsc{Safe-AppTune} excludes forbidden values before search and rejects 4 safety-violating candidates per run after optional repair, without consuming the evaluation budget. It evaluates no rule-violating configurations, whereas \textsc{Perf.-Only} and \textsc{Post-hoc} each evaluate 18 safety-violating and 26 policy-violating configurations per run.
These results show that filtering final recommendations does not prevent rule-violating evaluations. Integrating validation into search enforces the encoded constraints before evaluation, reserving the evaluation budget for compliant candidates.

\begin{figure}[t]
    \centering
    \includegraphics[width=0.80\linewidth]{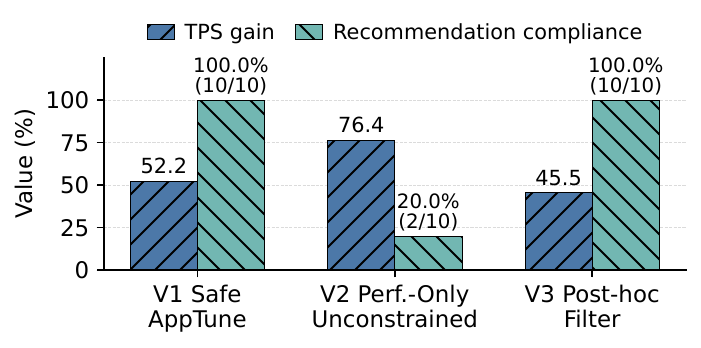}
    \vspace{-10pt}
    \caption{TPS gain over default ext4 and recommendation compliance. Compliance is the fraction of returned configurations satisfying all encoded deployment rules. Labels show compliant/returned recommendation counts. Each recommendation is counted once, independently of repeated performance measurements.}
    \label{fig:exp3-performance-safety}
    \vspace{-10pt}
\end{figure}

\textbf{Performance and compliance.}
Fig.~\ref{fig:exp3-performance-safety} compares TPS gains over default ext4 and compliance with deployment rules.
Each variant uses the same evaluation budget and returns one configuration per run across 10 runs. \textsc{Perf.-Only} achieves the highest mean TPS gain, 76.4\%, but only 2/10 recommendations are compliant. \textsc{Safe-AppTune} and \textsc{Post-hoc} return 10/10 compliant recommendations, with mean gains of 52.2\% and 45.5\%, respectively.
These results show that higher TPS does not ensure compliance. Integrating validation into search yields better-performing compliant recommendations than post-hoc filtering under the same budget.

\subsection{Practical Cost and Robustness}
\label{sec:overhead-robustness}

\textbf{LLM inference cost.}
Each evaluated tuning task invokes the LLM once via a private API for intent inference, off the file-system I/O path.
Table~\ref{tab:llm-cost} reports a mean request latency of 10.98\,s and an estimated cost of \$0.01632 per task.
This one-time inference overhead is small relative to benchmark execution and is amortized over search. It does not grow with the number of candidate evaluations.

\begin{table}[t]
    \centering
    \small
    \caption{API overhead of LLM-based intent inference.}
    \vspace{-5pt}
    \label{tab:llm-cost}
    \begin{tabular}{lr}
        \toprule
        \textbf{Metric} & \textbf{Value} \\
        \midrule
        Mean request latency      & 10.98\,s \\
        P95 request latency       & 16.01\,s \\
        Input tokens / request    & 9,619.65 \\
        Output tokens / request   & 78.10 \\
        Calls / tuning task       & 1 \\
        Estimated API cost / task & \$0.01632 \\
        \bottomrule
    \end{tabular}
    \vspace{-5pt}
\end{table}

\begin{figure}[t]
    \centering
    \includegraphics[width=0.95\linewidth]{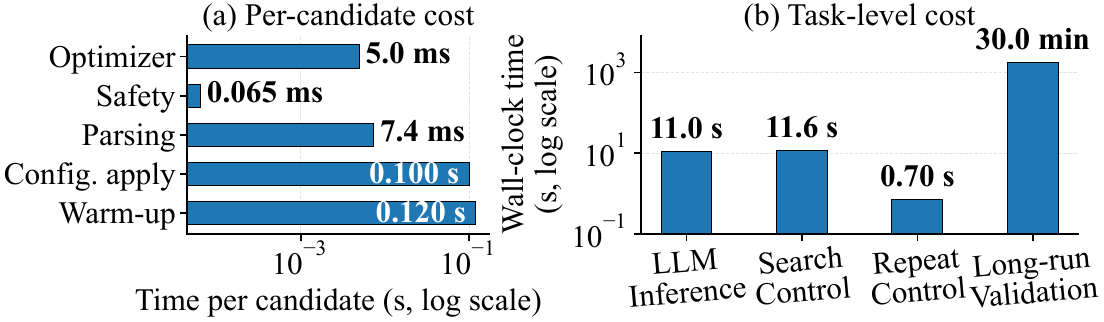}
    \vspace{-10pt}
    \caption{Operational cost of \ourmethod. (a) Per-candidate control overhead, excluding benchmark execution. (b) Control costs for a 50-candidate search and final repeats, alongside one-time LLM inference and optional long-running validation.}
    \vspace{-15pt}
    \label{fig:cost-breakdown}
\end{figure}

\textbf{Tuning control overhead.}
Fig.~\ref{fig:cost-breakdown} reports control overhead excluding benchmark execution, together with the total elapsed time for long-running validation.
\ourmethod~incurs approximately 0.23\,s per candidate and 11.6\,s for 50 candidates, dominated by configuration application and control-side warm-up. Optimizer computation and safety validation take 5\,ms and 0.065\,ms per candidate, respectively.
These results show that optimization and validation add little computational overhead. Inference and search control remain off the application I/O path, with costs small relative to benchmark execution.

\textbf{Long-running validation.}
We re-evaluate each final recommendation for 30 minutes to assess delayed writeback and sustained performance.
Table~\ref{tab:long-run} shows that configurations retain 93.3--94.2\% of their gains from 600-second tuning runs, with no performance reversal.
These results show that configurations selected from short runs preserve most of their benefits over the tested duration.

\begin{table}[t]
    \centering
    \small
    \caption{Gains over default on each workload's primary objective.}
    \vspace{-5pt}
    \label{tab:long-run}
    \begin{tabular}{lcc}
        \toprule
        \textbf{Workload} &
        \textbf{600-s Gain} &
        \textbf{30-min Gain} \\
        \midrule
        MySQL-W          & 39.5\% & 37.2\% \\
        MySQL-R          & 59.4\% & 55.8\% \\
        RocksDB          & 42.4\% & 39.7\% \\
        Enterprise-Graph & 32.8\% & 30.6\% \\
        \bottomrule
    \end{tabular}
    \vspace{-10pt}
\end{table}

\textbf{Crash/recovery validation.}
We terminate \texttt{mysqld} with \texttt{SIGKILL} or the VM with \texttt{virsh destroy} during active writes, while the host and storage remain powered. Each group undergoes 30 trials per fault type; \ourmethod~uses ten trials from each of three tuning seeds. After restarting from the crashed disk state, we check startup, table and transaction integrity, and preservation of acknowledged transactions recorded by an external client.
With identical synchronous database settings, \textsc{Default} and \ourmethod~pass all checks in every trial (Table~\ref{tab:crash-recovery}). The asynchronous control uses default ext4 with relaxed database log synchronization. It passes startup and integrity checks, but preserves all acknowledged transactions in only 9/30 process-fault and 5/30 VM-fault trials.
These results support recovery and acknowledged-transaction preservation for the tested recommendations.

\begin{table}[t]
    \centering
    \small
    \setlength{\tabcolsep}{4pt}
    \caption{MySQL recovery under process and VM faults.
    Entries show passing trials / total injections.}
    \vspace{-5pt}
    \label{tab:crash-recovery}
    \begin{tabular}{@{}llccc@{}}
        \toprule
        Configuration &
        Fault &
        Restart &
        Integrity &
        \shortstack{ACKs\\preserved} \\
        \midrule
        Default
        & Process & 30/30 & 30/30 & 30/30 \\
        \ourmethod{}
        & Process & 30/30 & 30/30 & 30/30 \\
        Async control
        & Process & 30/30 & 30/30 & 9/30 \\
        \midrule
        Default
        & VM & 30/30 & 30/30 & 30/30 \\
        \ourmethod{}
        & VM & 30/30 & 30/30 & 30/30 \\
        Async control
        & VM & 30/30 & 30/30 & 5/30 \\
        \bottomrule
    \end{tabular}
\vspace{-15pt}
\end{table}

\section{Discussion}
\label{sec:discussion}

\textbf{Extension beyond ext4.}
We additionally test \ourmethod~on a three-node cluster running Ceph v17.2.7~\cite{weil2006ceph}. Objective-resolution accuracy remains 100\% on the same 72 descriptions with unchanged application-level requirements. 
We conduct preliminary end-to-end performance tests of the Ceph RADOS service using rados bench. For 4 KB read-only and write-only workloads, AppTune improves client-observed throughput by 137\% and 94\%, respectively, over the default configuration.

\textbf{Language-model sensitivity.}
GPT-5.5~\cite{openai2026gpt55} and GLM-5.2~\cite{zai2026glm52} also achieve 100\% objective-resolution accuracy on the same 72 descriptions. Broader evaluations across file systems, workloads, and language models remain future work.

\textbf{Safety scope.}
Validation enforces parameter constraints explicitly encoded by developers and deployment engineers.
Unknown restrictions or unmodeled parameter interactions may remain undetected; rule compliance is therefore not a complete correctness guarantee.
Future work will extend rule coverage through targeted testing and operational experience.

\section{Related Work}
\label{sec:related}

\subsection{File-System and Storage Tuning}

Recent studies of fast storage devices and I/O paths show that storage-layer decisions shape application-visible performance~\cite{cui2024smartnetssd, yang2024lbz}. File-system and storage tuners use empirical search, reinforcement learning, and numerical optimization to explore configuration spaces and adapt settings to observed workloads~\cite{li2017capes, lu2022adsts, cao2018towards, lyu2020sapphire, zhu2022magpie}. \ourmethod~treats workload observations as evidence for resolving application intent into an explicit metric and optimization direction. Its search enforces encoded deployment constraints before candidate evaluation, while its historical reuse selects optimizer states for warm starts based on objective compatibility and context similarity.

These studies develop strategies for exploring configuration
spaces and adapting settings to observed workloads.
\ourmethod~focuses on the application objective and encoded
constraints that govern search, together with selection of
historical numerical search states by objective compatibility
and execution context.

\subsection{LLM-Assisted Configuration Reasoning}

Recent systems use LLMs to interpret manuals, logs, workload descriptions, and operational knowledge for tuning~\cite{egersdoerfer2025stellar, giannakouris2025lambda, li2025agenttune}. GPTuner uses LLM-derived knowledge to refine the search space and guide Bayesian optimization~\cite{lao2023gptuner}. However, LLM-generated configurations may be incomplete, inconsistent, or unsafe.
\ourmethod~separates language interpretation, numerical search, and candidate validation. Language processing resolves a supported application metric and optimization direction; numerical search reuses optimizer states based on objective compatibility and context similarity; validation enforces explicitly encoded deployment rules.

\section{Conclusion}

This paper introduces \ourmethod, an application-centric file-system tuning framework.
\ourmethod~infers application intent, searches configurations under the current application, and validates candidates with explicit safety constraints.
Our evaluation on ext4/Linux shows that \ourmethod~improves application-level performance while keeping recommendations deployable.
The results suggest that file-system tuning should treat workloads as evidence about application behavior, rather than as the optimization target itself. In future work, we will extend \ourmethod~beyond ext4 to additional file systems and evaluate its generality under more diverse deployment environments.


\bibliographystyle{IEEEtran}
\bibliography{ref}

\end{document}